\documentclass{article}
\usepackage{spconf,amsmath,graphicx,amssymb}

\title{Bridging Sparse Arrays: Variable-Array Reconstruction for Latent Acoustic Mapping}

\sixauthors
{{\em Philipp J. Schmidt}$^{1}$\thanks{QMUL authors conducted all technical work provided all access to datasets and creation of source code. Meta authors provided research advice and manuscript feedback in an advisory capacity.}}
{{\em Juan Azcarreta}$^{2}$}
{{\em Sohyun Im}$^{1}$}
{{\em Adrian St\k{e}pień}$^{2}$} 
{{\em Çağdaş Bilen}$^{2}$}
{{\em Iran R. Roman}$^{1}$}
{Queen Mary University of London}
{Meta Reality Labs Research}

\usepackage[hidelinks]{hyperref}
\usepackage{graphicx}
\usepackage{multirow}
\usepackage[table]{xcolor}
\usepackage{svg}
\usepackage{siunitx}
\usepackage{cleveref}
\usepackage{tabularx}
\usepackage{array}
\usepackage{ragged2e}
\usepackage{booktabs}
\usepackage{dblfloatfix}
\usepackage{float}
\usepackage{placeins}
\usepackage{pgfplots}
\usepackage{pgfplotstable}
\usepackage{xcolor}
\usepackage{hhline}
\usepackage[T1]{fontenc}

\makeatletter

\usetikzlibrary{calc, matrix}
\usepgfplotslibrary{groupplots}
\pgfplotsset{compat=1.18}

\newcommand{\second}[1]{\underline{#1}}

\newcolumntype{Y}{>{\RaggedRight\arraybackslash}X}

\definecolor{encoderlight}{HTML}{9BC6F5}
\definecolor{encoderdark}{HTML}{3B8EED}
\definecolor{rvqlight}{HTML}{C2C8FE}
\definecolor{rvqdark}{HTML}{8185D9}
\definecolor{upsamplerlight}{HTML}{D65982}
\definecolor{tokencomparisonlight}{HTML}{80CF54}
\definecolor{transformerlight}{HTML}{FFCC99}
\definecolor{transformerdark}{HTML}{F2902F}
\definecolor{decoderlight}{HTML}{9FD4EA}
\definecolor{decoderdark}{HTML}{3CAAD5}

\begin{document}
\ninept
\maketitle


\begin{abstract}
    Acoustic imaging systems typically assume fixed microphone counts and geometries, limiting their use with sparse or changing arrays. We introduce Variable-Array Reconstruction for Latent Acoustic Mapping (VAR-LAM), a geometry-conditioned extension of LAM that reconstructs a target-array cross-spectral matrix (CSM) from arbitrary subsets of observed microphones. Shared microphone--frequency encoding and residual vector quantisation create a common latent space in which missing microphone tokens are inferred before CSM reconstruction by a steering-matrix decoder. Upsampling from four observed microphones to a 32-channel Eigenmike, rather than using matched-channel reconstruction, reduces localisation error from 27.8° to 10.4° on LOCATA and from 24.3° to 13.9° on STARSS23. One arbitrary-input model remains competitive across 4--32 observed microphones and different array shapes. VAR-LAM generally reduces localisation error relative to LAM baselines, although localisation recall is lower.
\end{abstract}


\begin{keywords}
    direction-of-arrival, acoustic mapping, microphone array processing, acoustic vision
\end{keywords}


\vspace{-.4em}
\section{Introduction}
\label{sec:introduction}
\vspace{-.4em}

Acoustic imaging (or acoustic vision) creates a spherical acoustic map showing the directional distribution of sound energy from multichannel recordings, but its spatial resolution depends on microphone count, aperture, and geometry. Deep learning can refine spatial maps~\cite{roman2024} and Latent Acoustic Mapping (LAM) is a self-supervised method that learns by reconstructing the cross-spectral matrix (CSM)~\cite{lam}. However, LAM is sensitive to array sparsity~\cite{schmidtIwaenc}.

Geometry-invariant localisers combine audio and array geometry through GCC-PHAT and microphone-pair coordinates~\cite{neural_srp}, positional channel encodings~\cite{gi_doaenet}, joint audio--geometry--grid embeddings~\cite{agg_rl}, or geometry-aware spatial tokens~\cite{phasecoder}. They primarily learn supervised coordinate prediction, whereas our objective is to reconstruct a physically structured CSM from unlabelled recordings.

A complementary line of work reconstructs spatial signals through virtual spherical microphones~\cite{lubeck2023}, neural Ambisonics encoding~\cite{heikkinen2024}, physics-informed spherical upsampling~\cite{miotello2024}, or learned tetrahedral-to-Eigenmike covariance mapping~\cite{cnn_cov_upsampling}. These methods generally assume fixed observed and target arrays. Recent approaches motivate target-array reconstruction by requiring acoustic images derived from 32-channel Eigenmike recordings to be estimated from four observed microphones~\cite{stairs}. We aim to reconstruct the CSM of a prescribed microphone geometry (the target array) from varying subsets of its microphones through self-supervised learning. This objective resembles joint-embedding predictive architectures, which infer masked target representations from observed context~\cite{jepa,ijepa}.

We introduce VAR-LAM
\footnote{Source code: \href{https://github.com/facebookresearch/var-lam}{\texttt{github.com/facebookresearch/VAR-LAM}}}
to provide this capability. A channel-shared encoder and residual vector quantisation place microphones in one discrete latent space. A geometry-conditioned Transformer completes the target-array tokens, and LAM's steering decoder reconstructs its CSM. Experiments with $4$, $8$, $16$, $24$, and $32$ observed microphones on two unseen real-world datasets examine whether target-array reconstruction improves sparse-array localisation, whether one model generalises across array geometries, and which components enable this transfer.


\vspace{-.4em}
\section{Model}
\label{sec:model}
\vspace{-.4em}

\begin{figure*}[!t]
    \centering
    \includegraphics[width=\textwidth]{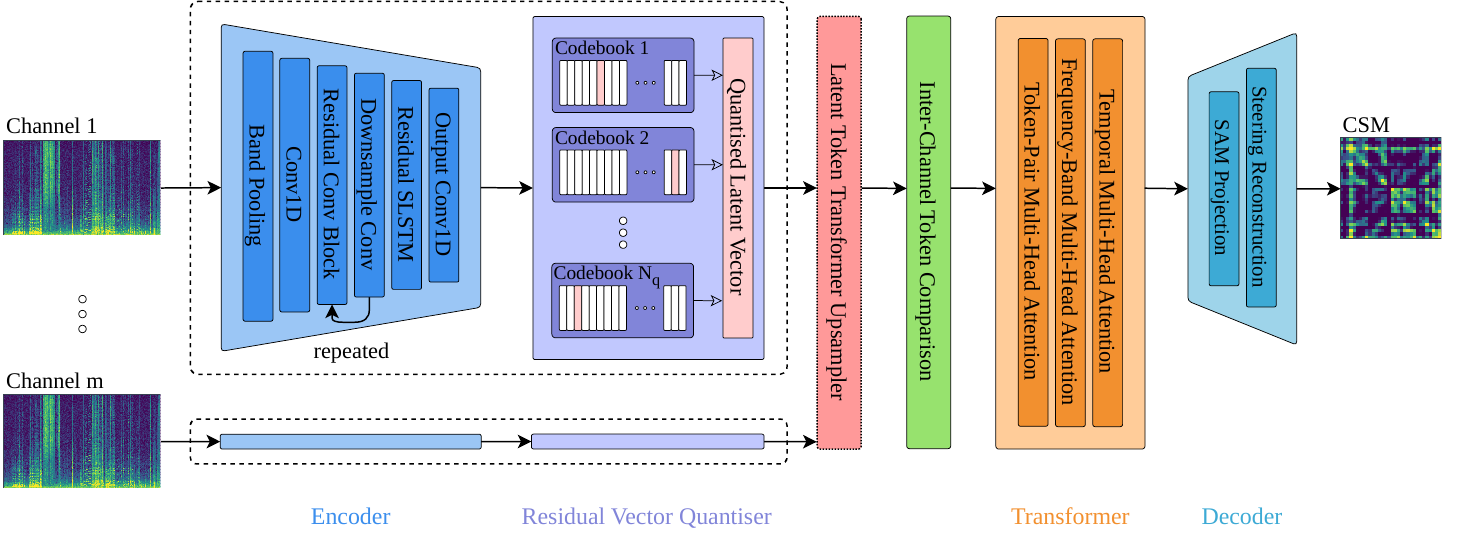}
    \vspace{-2.3em}
    \caption{VAR-LAM architecture for encoding multichannel audio into a latent representation and reconstructing cross-spectral matrices (CSMs) for acoustic imaging. The model combines LAM's geometry-based steering-matrix decoder with an EnCodec-style convolutional encoder and residual vector quantisation (RVQ)~\cite{lam,encodec}. Shared encoder and RVQ weights process each microphone--band stream, with a single codebook shared across all $N_q$ RVQ stages. A geometry-conditioned latent token Transformer upsampler predicts inter-channel relations and reconstructs missing microphone tokens when the observed microphone count is smaller than the target array size. Within the steering-matrix decoder, features are projected onto the band-wise spherical acoustic map (SAM) before steering-matrix reconstruction of the CSM.}
    \label{fig:model_architecture}
    \vspace{-1em}
\end{figure*}

VAR-LAM (\Cref{fig:model_architecture}) maps $M_{\mathrm{obs}}$ observed microphones, indexed by $m\in\{1,\ldots,M_{\mathrm{obs}}\}$, to band-wise CSMs for an $M_{\mathrm{out}}$-microphone target array, combining LAM's steering-matrix decoder~\cite{lam} with SoundStream- and EnCodec-style encoding and residual vector quantisation (RVQ)~\cite{encodec,soundstream}.

\noindent\textbf{Shared encoder.}
The complex short-time Fourier transform (STFT) is represented by real and imaginary components, whose frequency bins are grouped into frequency bands following LAM~\cite{lam} and pooled within each band using learned softmax weights. One EnCodec-style encoder~\cite{encodec} maps every microphone--band stream to a shared latent space. It comprises a width-$32$, kernel-$7$ input projection; four single-residual-block downsampling stages with strides $(2,4,5,8)$ and width doubled after each; a one-layer residual scalar long short-term memory (SLSTM); and a kernel-$7$ projection to $D=256$-dimensional tokens. The stride product gives a nominal $320$-fold temporal reduction~\cite{soundstream}, in this case one latent frame per two-second input. Geometry introduces microphone identity.

\noindent\textbf{Residual vector quantisation.}
Each encoder token is quantised by an $N_q=8$-stage RVQ that successively quantises the residual~\cite{encodec,rqvae}. A codebook of $K=1024$ embeddings is shared across stages, microphones, and bands. Lookup uses cosine similarity~\cite{improved_vqgan}; the codebook is initialised with $k$-means, updated by exponential moving averages with decay $0.99$, and refreshed from batch samples when entries become inactive~\cite{soundstream}. An EnCodec-style commitment loss regularises the encoder tokens~\cite{encodec}.

\noindent\textbf{Latent token Transformer upsampler.}
For $M_{\mathrm{obs}}<M_{\mathrm{out}}$, a two-layer Transformer decoder reconstructs missing microphone tokens independently per band and latent frame~\cite{transformer}. Its memory comprises the $D$-dimensional observed tokens with projected three-dimensional microphone-position embeddings, while each target microphone is represented by a learned query with its own position embedding. Each layer has $16$ heads and a $2D$-wide feed-forward block. Observed tokens replace the corresponding predictions.

\noindent\textbf{Token comparison.}
Because CSM spatial information is relational, each of the $N_{\mathrm{pair}}=M_{\mathrm{out}}(M_{\mathrm{out}}+1)/2$ upper-triangular pairs $(i,j)$ contains both tokens, their signed and absolute differences, element-wise product, and cosine similarity. An MLP projects these features plus band and diagonal embeddings, microphone positions, displacement, and distance to dimension $D$.

\noindent\textbf{Transformer.}
Four factorised Transformer blocks contextualise pair features separately across microphone pairs, frequency bands, and latent frames~\cite{transformer,axial_attention}. Each branch applies $16$-head pre-normalised self-attention with a residual connection, then a $4D$-wide GELU feed-forward layer; temporal attention uses sinusoidal positions.

\noindent\textbf{Steering-matrix decoder.}
The steering-matrix decoder constrains the latent representation to explain a valid target-array CSM~\cite{lam}. A $2D$-wide MLP and softplus map pair-averaged features to $N=128$ non-negative directional powers $\mathbf{x}_k$ for band $k$. The target steering matrix $\mathbf{A}_k\in\mathbb{C}^{M_{\mathrm{out}}\times N}$ reconstructs
\begin{equation}
    \widehat{\mathbf{C}}_k=\mathbf{A}_k\operatorname{diag}(\mathbf{x}_k)\mathbf{A}_k^{\mathsf{H}},
    \label{eq:csm_reconstruction}
\end{equation}
where $(\cdot)^{\mathsf{H}}$ denotes conjugate transpose, yielding a Hermitian $\widehat{\mathbf{C}}_k\in\mathbb{C}^{M_{\mathrm{out}}\times M_{\mathrm{out}}}$; remaining details follow LAM~\cite{lam}.


\vspace{-.4em}
\section{Methodology}
\label{sec:methodology}
\vspace{-.4em}

Unless stated otherwise, LAM baselines follow Schmidt et al.~\cite{schmidtIwaenc}. The target array is the 32-channel Eigenmike for \textit{upsampling} and the observed array for \textit{matched-channel} reconstruction. LAM \textit{upsampled} uses a \textit{fixed-input} super-resolution convolutional neural network (SRCNN) to upsample the observed CSM to $32\times32$ \cite{srcnn}. LAM \textit{arbitrary input} uses a mask-conditioned SRCNN to reconstruct missing entries in a zero-filled $32\times32$ CSM.

\vspace{-.4em}
\subsection{Datasets}
\label{subsec:methodology:datasets}
\vspace{-.4em}

Training uses \qty{570}{\minute} of synthetic AudibleLight~\cite{audiblelight} and \qty{640}{\minute} of real EigenScape~\cite{eigenscapeDataset} audio, split $80/20$ by recording into training and validation sets. We evaluate generalisation on unseen LOCATA development tasks 1--4~\cite{locata} and STARSS23's 32-channel \textit{dev-test-sony} split~\cite{starss}, provided by STAIRS26~\cite{stairs} (hereafter STARSS23).

\vspace{-.4em}
\subsection{Training}
\label{subsec:methodology:training}
\vspace{-.4em}

Models are trained end-to-end on \qty{2}{\second} windows with a \qty{1}{\second} hop. Following LAM~\cite{lam,schmidtIwaenc}, audio is resampled to \qty{24}{\kilo\hertz}; the STFT uses \qty{100}{\milli\second} frames with a \qty{50}{\milli\second} hop and nine linearly spaced, \qty{50}{\hertz}-wide bands from \qty{1.5}{\kilo\hertz} to \qty{4.5}{\kilo\hertz}. AdamW uses batches of $48$ and a $10^{-4}$ learning rate reduced on plateaus. Gradients are clipped to $1.0$; training stops after ten epochs without a lower validation loss.

\textit{Fixed-input} models are trained on one observed microphone subset each. The \textit{arbitrary-input} model samples observed microphones without replacement and cycles across epochs through $M_{\mathrm{obs}}\in\{4,8,16,24,32\}$. We distinguish \textit{matched-channel} reconstruction ($M_{\mathrm{obs}}=M_{\mathrm{out}}$) from \textit{upsampling} ($M_{\mathrm{obs}}<M_{\mathrm{out}}=32$).

We extend LAM's MSETV loss~\cite{lam} by separating its MSE ($\mathcal{L}_{\text{shape}}$) and total-variation ($\mathcal{L}_{\text{TV}}$) terms, normalising MSE by batch variance, and adding RVQ commitment ($\mathcal{L}_{\text{comm}}$)~\cite{encodec}, off-diagonal CSM MSE ($\mathcal{L}_{\text{off}}$), and complex-coherence MSE ($\mathcal{L}_{\text{coh}}$). The latter is computed between target and reconstruction after normalising each $C_{ij}$ by $\sqrt{C_{ii}C_{jj}}$~\cite{carter1987coherence}; both CSM-specific additions emphasise inter-channel structure over diagonal power.
The overall objective is
\begin{equation}
    \mathcal{L} = \mathcal{L}_{\text{shape}} +  \mathcal{L}_{\text{TV}} + \mathcal{L}_{\text{comm}} + 0.5\mathcal{L}_{\text{off}} + 0.5\mathcal{L}_{\text{coh}}.
    \label{eq:combined_loss}
\end{equation}
EnCodec's gradient balancer rescales the main CSM terms by gradient norm so their configured weights control their contributions~\cite{encodec}. When evaluating only the upper triangle, off-diagonal entries receive twice the weight to account for Hermitian symmetry.

\begin{table}[!t]
    \vspace{-.7em}
    \centering
    \caption{Localisation and retrieval on LOCATA and STARSS23. Configurations denote $M_\mathrm{obs}\to M_\mathrm{out}$; LE, LR, and PtR are localisation error, localisation recall, and the prediction-to-reference count ratio. \textit{Fixed-input} VAR-LAM uses a separate model per configuration for \textit{matched-channel} reconstruction or \textit{upsampling}. Asterisks~$^*$ mark \textit{arbitrary-input} models using one model across observed microphone counts. Values after $\pm$ are sample standard deviations across files. Within each column and model type, boldface and underlining mark the best and second-best values.}
    \label{table:localisation_performance_varlam_lam}
    \renewcommand{\arraystretch}{1.00}
    \setlength{\tabcolsep}{3pt}
    \vspace{.5em}
    \begingroup
\footnotesize
\setlength{\tabcolsep}{1pt}
\renewcommand{\arraystretch}{0.9}
\newcommand{\cfg}[2]{%
    \makebox[1.5em][r]{\ensuremath{#1}}%
    \ensuremath{\,\to\,}%
    \makebox[1.5em][l]{\ensuremath{#2}}}
\newcommand{\sd}[1]{{\scriptsize\ensuremath{\pm\,#1}}}
\newcolumntype{E}{>{\hsize=0.85\hsize\RaggedLeft\arraybackslash}X}
\newcolumntype{I}{>{\hsize=1.2\hsize\RaggedRight\arraybackslash}X}
\newcolumntype{P}{>{\hsize=0.9\hsize\centering\arraybackslash}X}

\begin{tabularx}{\columnwidth}{@{}l|E@{\hspace{0.1em}}IE@{\hspace{0.1em}}IP|E@{\hspace{0.1em}}IE@{\hspace{0.1em}}IP@{}}
    \toprule
    \multirow{2}{*}{\shortstack[c]{\textbf{Configuration}\\
            $M_{\mathrm{obs}}\to M_{\mathrm{out}}$}}
     & \multicolumn{5}{c}{\textbf{LOCATA}}
     & \multicolumn{5}{c}{\textbf{STARSS23}}                                                                                \\
    \cmidrule(lr){2-6}\cmidrule(lr){7-11}
     & \multicolumn{2}{c}{\textbf{LE} ($^\circ$) $\downarrow$}
     & \multicolumn{2}{c}{\textbf{LR} $\uparrow$}
     & \textbf{PtR}
     & \multicolumn{2}{c}{\textbf{LE} ($^\circ$) $\downarrow$}
     & \multicolumn{2}{c}{\textbf{LR} $\uparrow$}
     & \textbf{PtR}                                                                                                         \\
    \midrule

    \multicolumn{11}{@{}l}{\textbf{VAR-LAM} \textit{matched-channel}}                                                               \\
    \cfg{4}{4}
     & 27.8                                                    & \sd{50.6} & 0.28             & \sd{0.27} & 1.9
     & 24.3                                                    & \sd{42.4} & 0.13             & \sd{0.13} & 0.8             \\
    \cfg{8}{8}
     & 13.5                                                    & \sd{2.6}  & 0.44             & \sd{0.31} & 2.1
     & 13.5                                                    & \sd{2.7}  & 0.30             & \sd{0.25} & 1.1             \\
    \cfg{16}{16}
     & \underline{9.7}                                         & \sd{2.4}  & \underline{0.72} & \sd{0.22} & 1.9
     & 17.1                                                    & \sd{30.9}
     & 0.25                                                    & \sd{0.22}
     & 0.9                                                                                                                  \\
    \cfg{24}{24}
     & 10.3                                                    & \sd{1.9}  & 0.67             & \sd{0.26} & \underline{1.6}
     & \underline{11.1}                                        & \sd{3.1}  & \underline{0.37} & \sd{0.23} & \underline{1.1} \\
    \cfg{32}{32}
     & \textbf{9.0}                                            & \sd{2.1}  & \textbf{0.80}    & \sd{0.21} & \textbf{1.6}
     & \textbf{10.9}                                           & \sd{2.1}  & \textbf{0.50}    & \sd{0.23} & \textbf{1.0}    \\
    \addlinespace[2pt]

    \multicolumn{11}{@{}l}{\textbf{VAR-LAM} \textit{upsampling}}                                                             \\
    \cfg{4}{32}
     & 10.4                                                    & \sd{2.3}  & 0.53             & \sd{0.34} & \underline{1.5}
     & 13.9                                                    & \sd{3.0}  & 0.14             & \sd{0.13} & 0.7             \\
    \cfg{8}{32}
     & 9.5                                                     & \sd{2.4}  & 0.65             & \sd{0.27} & \textbf{1.5}
     & \underline{11.9}                                        & \sd{2.2}
     & \underline{0.35}                                        & \sd{0.23}
     & 0.8                                                                                                                  \\
    \cfg{16}{32}
     & \underline{9.3}                                         & \sd{2.5}  & \underline{0.73} & \sd{0.23} & 1.6
     & 17.9                                                    & \sd{30.7}
     & 0.34                                                    & \sd{0.25}
     & \underline{0.9}                                                                                                      \\
    \cfg{24}{32}
     & \textbf{9.1}                                            & \sd{3.0}  & \textbf{0.73}    & \sd{0.23} & 1.6
     & \textbf{11.3}                                           & \sd{2.3}
     & \textbf{0.40}                                           & \sd{0.24}
     & \textbf{1.0}                                                                                                         \\
    \midrule

    \multicolumn{11}{@{}l}{\textbf{VAR-LAM} \textit{arbitrary input}}                                                       \\
    \cfg{4}{32^{*}}
     & 13.0                                                    & \sd{1.9}  & 0.50             & \sd{0.28} & \textbf{1.5}
     & 20.2                                                    & \sd{30.2} & 0.17             & \sd{0.17} & 0.8             \\
    \cfg{8}{32^{*}}
     & 11.3                                                    & \sd{2.3}  & 0.65             & \sd{0.28} & 1.7
     & 18.6                                                    & \sd{30.6} & 0.31             & \sd{0.21} & 0.8             \\
    \cfg{16}{32^{*}}
     & 10.1                                                    & \sd{3.2}  & 0.69             & \sd{0.27} & \underline{1.6}
     & 12.4                                                    & \sd{2.5}  & 0.36             & \sd{0.22} & 0.9             \\
    \cfg{24}{32^{*}}
     & \textbf{9.4}                                            & \sd{3.1}  & \underline{0.71} & \sd{0.25} & 1.7
     & \underline{12.3}                                        & \sd{2.3}
     & \underline{0.41}                                        & \sd{0.24}
     & \underline{1.0}                                                                                                      \\
    \cfg{32}{32^{*}}
     & \underline{9.5}                                         & \sd{3.2}  & \textbf{0.72}    & \sd{0.25} & 1.7
     & \textbf{12.2}                                           & \sd{2.3}
     & \textbf{0.43}                                           & \sd{0.23}
     & \textbf{1.0}                                                                                                         \\
    \midrule

    \multicolumn{11}{@{}l}{\textbf{LAM} \textit{upsampling / arbitrary input}}                                               \\
    \cfg{4}{32}
     & 15.6                                                    & \sd{5.6}  & \textbf{0.97}    & \sd{0.02} & 2.1
     & 64.9                                                    & \sd{37.1}
     & \textbf{0.85}                                           & \sd{0.08}
     & 1.2                                                                                                                  \\
    \cfg{4}{32^{*}}
     & 18.2                                                    & \sd{12.0} & \underline{0.96} & \sd{0.03} & 1.8
     & 62.5                                                    & \sd{34.1}
     & \underline{0.75}                                        & \sd{0.11}
     & 0.9                                                                                                                  \\
    \cfg{8}{32^{*}}
     & 31.9                                                    & \sd{17.8} & 0.96             & \sd{0.03} & 1.8
     & 67.7                                                    & \sd{30.0}
     & 0.75                                                    & \sd{0.11}
     & 1.0                                                                                                                  \\
    \cfg{16}{32^{*}}
     & 15.6                                                    & \sd{4.8}  & 0.80             & \sd{0.11} & 1.2
     & 42.9                                                    & \sd{23.0}
     & 0.70                                                    & \sd{0.10}
     & 0.8                                                                                                                  \\
    \cfg{24}{32^{*}}
     & \textbf{13.8}                                           & \sd{6.8}  & 0.75             & \sd{0.14} & \underline{1.1}
     & \underline{24.2}                                        & \sd{15.6}
     & 0.65                                                    & \sd{0.11}
     & 0.7                                                                                                                  \\
    \cfg{32}{32^{*}}
     & \underline{14.5}                                        & \sd{5.6}  & 0.75             & \sd{0.15} & \textbf{1.0}
     & \textbf{21.6}                                           & \sd{15.1}
     & 0.64                                                    & \sd{0.10}
     & 0.6                                                                                                                  \\
    \bottomrule
\end{tabularx}
\endgroup

    \vspace{-1em}
\end{table}

\vspace{-.4em}
\subsection{Evaluation}
\label{subsec:methodology:evaluation}
\vspace{-.4em}

We evaluate localisation error (LE) and recall (LR), CSM reconstruction, and computational efficiency. Inference uses an \qty{80}{\giga\byte} NVIDIA A100 GPU, \qty{2}{\second} windows, a \qty{100}{\milli\second} hop, and batch size $1$.

Band-summed power maps yield at most three direction of arrival (DoA) candidates per frame through adaptive peak clustering. Candidates below $30\%$ of the frame maximum or $5\%$ of its spatial mass are discarded; peaks within \ang{25} are merged, then linked across frames within \ang{20}. In class-agnostic sound event localisation and detection (SELD) evaluation~\cite{schmidtIwaenc,politis2020overview}, all sources share one class and VAR-LAM predictions match references frame-wise within \ang{20}. LE measures mean angular error over matches, with \ang{180} assigned to files without matches, LR measures the fraction of matched references, and the prediction-to-reference count ratio (PtR) helps distinguish underprediction from poor matching as causes of low LR. We report file-wise means and sample standard deviations.

After ten warm-up passes per stage, we report mean processing time and GFLOPs per input STFT frame across LOCATA windows, alongside peak CUDA memory.

Correlation matrix distance (CMD) compares the 32-channel target CSM with outputs after token comparison and the steering-matrix decoder, the only stages yielding directly reconstructible CSMs~\cite{cmd}. CMD ranges from $0$ (perfect correlation) to $1$ (orthogonality). For each window, we compute the pooled STFT energy share of each band as its mean squared feature magnitude across microphones and STFT frames, normalised by the sum across bands. These shares weight the aggregate CMD.


\vspace{-.4em}
\section{Results}
\label{sec:results}
\vspace{-.4em}

\begin{table}[!t]
    \vspace{-.7em}
    \centering
    \caption{Localisation error (LE) and recall (LR) on LOCATA and STARSS23 for VAR-LAM and LAM across four-microphone array shapes. \textit{Fixed-input} VAR-LAM uses a separate model per array shape, whereas \textit{arbitrary-input} models use a single model across array shapes. Values after $\pm$ are sample standard deviations across files. Within each column and model type, boldface and underlining mark the best and second-best values.}
    \label{table:localisation_performance_4ch_microphone_layout}
    \renewcommand{\arraystretch}{1.00}
    \setlength{\tabcolsep}{3pt}
    \vspace{.5em}
    \begingroup
\footnotesize
\setlength{\tabcolsep}{3pt}
\renewcommand{\arraystretch}{0.9}
\newcommand{\cfg}[2]{%
  \makebox[1.5em][r]{\ensuremath{#1}}%
  \ensuremath{\,\to\,}%
  \makebox[1.5em][l]{\ensuremath{#2}}}
\newcommand{\sd}[1]{{\scriptsize\ensuremath{\;\;\pm\;#1}}}
\newcolumntype{E}{>{\hsize=0.15\hsize\RaggedLeft\arraybackslash}X}
\newcolumntype{I}{>{\hsize=1.2\hsize\RaggedRight\arraybackslash}X}
\newcolumntype{P}{>{\hsize=0.9\hsize\centering\arraybackslash}X}
\newcommand{\modelheader}[4]{%
  \multicolumn{9}{@{}l}{\textbf{#1} \textit{#2}}\\
  \multicolumn{9}{@{}l}{\cfg{#3}{#4}}\\}

\begin{tabularx}{\columnwidth}{@{}l|E@{\hspace{0.8em}}IE@{\hspace{0.8em}}I|E@{\hspace{0.8em}}IE@{\hspace{0.8em}}I@{}}
  \toprule
  \multirow{2}{*}{\shortstack[c]{\textbf{Configuration}\\
      Array shape}}
   & \multicolumn{4}{c}{\textbf{LOCATA}}
   & \multicolumn{4}{c}{\textbf{STARSS23}}                                                              \\
  \cmidrule(lr){2-5}\cmidrule(lr){6-9}
   & \multicolumn{2}{c}{\textbf{LE} ($^\circ$) $\downarrow$}
   & \multicolumn{2}{c}{\textbf{LR} $\uparrow$}
   & \multicolumn{2}{c}{\textbf{LE} ($^\circ$) $\downarrow$}
   & \multicolumn{2}{c}{\textbf{LR} $\uparrow$}                                                         \\
  \midrule

  \modelheader{VAR-LAM}{fixed input}{4}{4}
  \hspace{0.5em}tetrahedral
   & \underline{27.8}                                           & \sd{50.6}  & \underline{0.28}    & \sd{0.27}
   & \underline{24.3}                                           & \sd{42.4}  & 0.13             & \sd{0.13} \\
  \hspace{0.5em}horizontal
   & \textbf{24.4}                                        & \sd{51.7} & \textbf{0.43} & \sd{0.25}
   & \textbf{20.7}                                        & \sd{30.2} & \textbf{0.19}    & \sd{0.17} \\
  \hspace{0.5em}vertical
   & 73.3                                                    & \sd{84.6} & 0.20             & \sd{0.20}
   & 52.9                                                    & \sd{71.4} & 0.07             & \sd{0.11} \\
  \hspace{0.5em}random
   & 44.4                                                    & \sd{67.1} & 0.17             & \sd{0.20}
   & 31.4                                                    & \sd{50.5} & \underline{0.16} & \sd{0.21} \\
  \midrule

  \modelheader{VAR-LAM}{arbitrary input}{4}{32}
  \hspace{0.5em}tetrahedral
   & \underline{13.0}                                        & \sd{1.9}  & \underline{0.50} & \sd{0.28}
   & 20.2                                                    & \sd{30.2} & \underline{0.17} & \sd{0.17} \\
  \hspace{0.5em}horizontal
   & \textbf{11.8}                                           & \sd{2.3}  & \textbf{0.60}    & \sd{0.26}
   & \textbf{13.6}                                           & \sd{2.3}  & 0.13             & \sd{0.16} \\
  \hspace{0.5em}vertical
   & 59.3                                                    & \sd{77.6} & 0.31             & \sd{0.40}
   & 14.4                                                    & \sd{2.1}  & 0.16             & \sd{0.15} \\
  \hspace{0.5em}random
   & 13.3                                                    & \sd{1.3}  & 0.45             & \sd{0.35}
   & \underline{14.0}                                        & \sd{2.6}  & \textbf{0.23}    & \sd{0.18} \\
  \midrule

  \modelheader{LAM}{arbitrary input}{4}{32}
  \hspace{0.5em}tetrahedral
   & \textbf{18.2}                                           & \sd{12.0} & 0.96             & \sd{0.03}
   & 62.5                                                    & \sd{34.1} & \underline{0.75} & \sd{0.11} \\
  \hspace{0.5em}horizontal
   & 41.8                                                    & \sd{17.1} & 0.87             & \sd{0.08}
   & 79.4                                                    & \sd{24.3} & 0.73             & \sd{0.11} \\
  \hspace{0.5em}vertical
   & 25.8                                                    & \sd{7.4}  & \textbf{1.00}    & \sd{0.00}
   & \textbf{52.8}                                           & \sd{18.3} & \textbf{0.77}    & \sd{0.10} \\
  \hspace{0.5em}random
   & \underline{25.3}                                        & \sd{6.1}  & \underline{0.97} & \sd{0.02}
   & \underline{57.2}                                        & \sd{22.6} & 0.75             & \sd{0.11} \\
  \bottomrule
\end{tabularx}
\endgroup
    \vspace{-1em}
\end{table}

\begin{figure*}[!t]
    \vspace{-.5em}
    \centering
    \footnotesize
    \pgfplotstableread{
    Variant Encoder RVQ Upsampler PairMod Transformer Decoder Total
    Base          0.009529 0.003690 0.012625 0.189309 0.486724 0.000220 0.702
    NoTemporal    0.009529 0.003690 0.012625 0.189309 0.486486 0.000220 0.702
    NoToken       0.009529 0.003690 0.012625 0.097804 0.486724 0.000220 0.611
    NoTransformer 0.009529 0.003690 0.012625 0.189309 0.000000 0.000220 0.216
    Compact       0.009529 0.003690 0.012625 0.097804 0.000000 0.000220 0.124
    CompactNoLSTM 0.009529 0.003690 0.012625 0.097804 0.000000 0.000220 0.124
}\gflopsdata

\pgfplotstableread{
    Variant Encoder RVQ Upsampler PairMod Transformer Decoder Total
    Base          0.068983 0.110324 0.046403 0.031079 0.493088 0.016347 0.777
    NoTemporal    0.068636 0.111920 0.046835 0.031196 0.179481 0.015855 0.465
    NoToken       0.070380 0.111360 0.046893 0.019718 0.494419 0.016501 0.770
    NoTransformer 0.068983 0.110324 0.046403 0.031079 0.000000 0.016347 0.284
    Compact       0.069890 0.111163 0.046761 0.019691 0.000000 0.015493 0.274
    CompactNoLSTM 0.068417 0.111230 0.046307 0.019597 0.000000 0.015516 0.272
}\latencydata

\begin{tikzpicture}
    \begin{groupplot}[
            group style={group size=2 by 1, horizontal sep=0.65cm},
            width=0.44\textwidth,
            height=0.22\textwidth,
            xbar stacked,
            /pgf/bar width=9pt,
            symbolic y coords={
                    Base,
                    NoTemporal,
                    NoToken,
                    NoTransformer,
                    Compact,
                    CompactNoLSTM
                },
            y dir=reverse,
            ytick=data,
            yticklabels={
                    {baseline},
                    {$-$ temporal},
                    {$-$ token comp.},
                    {$-$ Transformer},
                    {$-$ token comp., Transformer},
                    {$-$ LSTM, token comp., \hspace*{1.1em}Transformer}
                },
            yticklabel style={
                    font=\scriptsize,
                    align=left,
                    text width=3.0cm
                },
            grid=major,
            grid style={gray!18},
            tick label style={font=\scriptsize},
            label style={font=\footnotesize},
            title style={font=\footnotesize},
            enlarge y limits=0.10,
            clip=false,
        ]
        \nextgroupplot[
            xlabel={GFLOPs per input STFT frame},
            xmin=0,
            xmax=0.9,
            xtick={0,0.2,0.4,0.6,0.8},
            title={Computational cost}
        ]
        \addplot+[fill=encoderlight, draw=black!55]
        table[x=Encoder,y=Variant] {\gflopsdata};
        \addplot+[fill=rvqlight, draw=black!55]
        table[x=RVQ,y=Variant] {\gflopsdata};
        \addplot+[fill=upsamplerlight, draw=black!55]
        table[x=Upsampler,y=Variant] {\gflopsdata};
        \addplot+[fill=tokencomparisonlight, draw=black!55]
        table[x=PairMod,y=Variant] {\gflopsdata};
        \addplot+[fill=transformerlight, draw=black!55]
        table[x=Transformer,y=Variant] {\gflopsdata};
        \addplot+[fill=decoderlight, draw=black!55]
        table[x=Decoder,y=Variant] {\gflopsdata};

        \node[font=\scriptsize,anchor=west] at (axis cs:0.702,Base) {0.702};
        \node[font=\scriptsize,anchor=west] at (axis cs:0.702,NoTemporal) {0.702};
        \node[font=\scriptsize,anchor=west] at (axis cs:0.611,NoToken) {0.611};
        \node[font=\scriptsize,anchor=west] at (axis cs:0.216,NoTransformer) {0.216};
        \node[font=\scriptsize,anchor=west] at (axis cs:0.124,Compact) {0.124};
        \node[font=\scriptsize,anchor=west] at (axis cs:0.124,CompactNoLSTM) {0.124};

        \nextgroupplot[
            xlabel={Processing time per input STFT frame [\unit{\milli\second}]},
            xmin=0,
            xmax=0.9,
            xtick={0,0.2,0.4,0.6,0.8},
            title={Processing time},
            yticklabels={,,,,,}
        ]
        \addplot+[fill=encoderlight, draw=black!55]
        table[x=Encoder,y=Variant] {\latencydata};
        \addplot+[fill=rvqlight, draw=black!55]
        table[x=RVQ,y=Variant] {\latencydata};
        \addplot+[fill=upsamplerlight, draw=black!55]
        table[x=Upsampler,y=Variant] {\latencydata};
        \addplot+[fill=tokencomparisonlight, draw=black!55]
        table[x=PairMod,y=Variant] {\latencydata};
        \addplot+[fill=transformerlight, draw=black!55]
        table[x=Transformer,y=Variant] {\latencydata};
        \addplot+[fill=decoderlight, draw=black!55]
        table[x=Decoder,y=Variant] {\latencydata};

        \node[font=\scriptsize,anchor=west] at (axis cs:0.777,Base) {0.777};
        \node[font=\scriptsize,anchor=west] at (axis cs:0.465,NoTemporal) {0.465};
        \node[font=\scriptsize,anchor=west] at (axis cs:0.770,NoToken) {0.770};
        \node[font=\scriptsize,anchor=west] at (axis cs:0.284,NoTransformer) {0.284};
        \node[font=\scriptsize,anchor=west] at (axis cs:0.274,Compact) {0.274};
        \node[font=\scriptsize,anchor=west] at (axis cs:0.272,CompactNoLSTM) {0.272};
    \end{groupplot}

    \matrix[
        matrix of nodes,
        anchor=north,
        column sep=0.4em,
        nodes={
                anchor=west,
                inner sep=0pt,
                font=\scriptsize
            }
    ] at ($(group c1r1.south west)!0.5!(group c2r1.south east)+(0,-0.75cm)$) {
        \tikz{\draw[fill=encoderlight,draw=black!55]
            (0,0) rectangle (0.22,0.11);} & Encoder &
        \tikz{\draw[fill=rvqlight,draw=black!55]
            (0,0) rectangle (0.22,0.11);} & RVQ &
        \tikz{\draw[fill=upsamplerlight,draw=black!55]
            (0,0) rectangle (0.22,0.11);} & Latent Token Transf. Upsampler &
        \tikz{\draw[fill=tokencomparisonlight,draw=black!55]
            (0,0) rectangle (0.22,0.11);} & Token comp. &
        \tikz{\draw[fill=transformerlight,draw=black!55]
            (0,0) rectangle (0.22,0.11);} & Transformer &
        \tikz{\draw[fill=decoderlight,draw=black!55]
            (0,0) rectangle (0.22,0.11);} & Decoder \\
    };
    \path ($(group c1r1.south west)!0.5!(group c2r1.south east)+(0,-1.35cm)$);
\end{tikzpicture}
    \vspace{-2em}
    \caption{Computational load of \textit{fixed-input} $4\to32$ component ablations. Left and right panels show GFLOPs and processing time, respectively, normalised by the number of input STFT frames. Stacked segments show model-stage contributions, with totals at bar ends. Rows compare the baseline with individual and combined removal of the SLSTM and temporal-attention branch, token comparison, and Transformer.}
    \label{fig:computational_load_comparison}
\end{figure*}
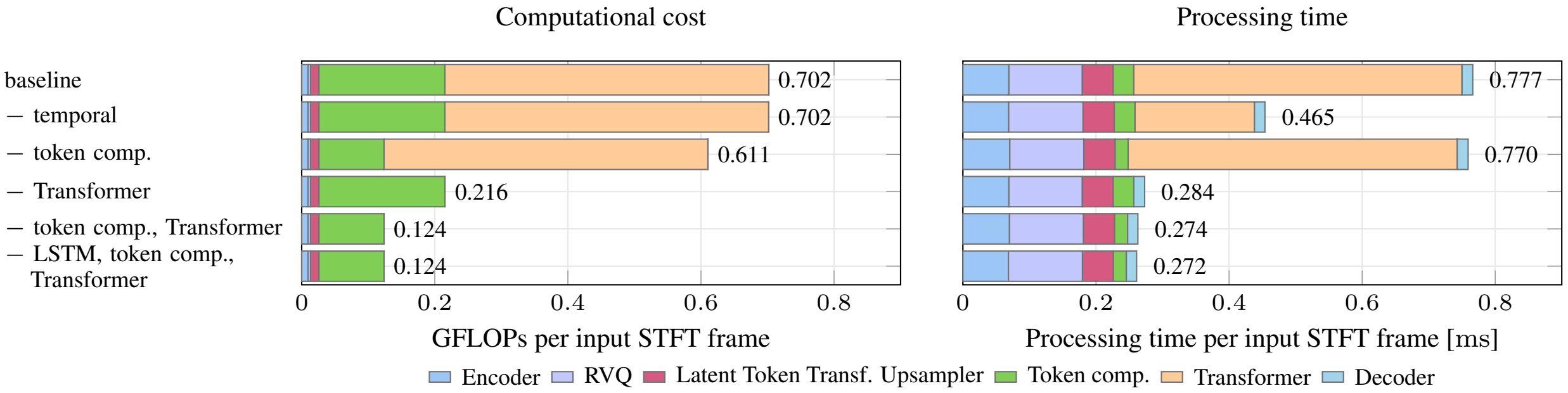

\vspace{-.4em}
\subsection{Localisation and retrieval performance}
\label{subsec:results:comparison_lam}
\vspace{-.4em}

\noindent\textbf{Target-array reconstruction.}
The clearest benefit of VAR-LAM is recovering angular accuracy with few observed microphones. Relative to $4\to4$ \textit{matched-channel} reconstruction, $4\to32$ \textit{upsampling} lowers LE from \ang{27.8} to \ang{10.4} on LOCATA and from \ang{24.3} to \ang{13.9} on STARSS23. LR rises from $0.28$ to $0.53$ only on LOCATA. On STARSS23, PtR $=0.7$ with LR $=0.14$ shows that low coverage is not merely underprediction. \textit{Upsampling} improves LE more consistently than LR. Increasing the observed microphone count generally helps, but gains plateau beyond 16 observed microphones. $32\to32$ performs best overall and $24\to32$ achieves the best \textit{fixed-input} \textit{upsampling} results. The high error and variance of \textit{fixed-input} $16\to32$ on STARSS23 suggest that array shape also matters.

\noindent\textbf{Arbitrary-input models.}
\textit{Fixed-input} VAR-LAM usually gives the best result, but one \textit{arbitrary-input} model remains competitive across all observed microphone counts. The LE gap is largest with few observed microphones and generally narrows as their number increases, with \textit{arbitrary-input} VAR-LAM outperforming \textit{fixed-input} VAR-LAM at 16 observed microphones on STARSS23.

\noindent\textbf{Comparison with LAM baselines.}
For all comparable configurations in \Cref{table:localisation_performance_varlam_lam}, VAR-LAM has lower LE on both datasets. For \textit{fixed-input} $4\to32$ on STARSS23, LE falls from \ang{64.9} to \ang{13.9}, indicating stronger cross-dataset generalisation. However, VAR-LAM with its current encoder implementation favours localisation accuracy over source coverage, reflecting an established trade-off~\cite{politis2020overview}. Its two-second temporal resolution may constrain recall and tracking of transient or moving sources.

\vspace{-.4em}
\subsection{Effect of the four-microphone array shape}
\label{subsec:results:microphone_layouts}
\vspace{-.4em}

\Cref{table:localisation_performance_4ch_microphone_layout} shows that array shape can matter as much as observed microphone count. The shapes comprise Eigenmike capsules $\{6,10,22,26\}$ (tetrahedral), $\{2,11,18,27\}$ (horizontal), $\{1,3,5,9\}$ (vertical), and $\{2,8,16,18\}$ (random), using one-based indices. The random subset is fixed across recordings. On both datasets, the horizontal shape yields the lowest LE for \textit{fixed-input} ($4\to4$) and \textit{arbitrary-input} ($4\to32$) VAR-LAM. With \textit{fixed-input} VAR-LAM, the horizontal shape also yields the highest LR, whereas the vertical shape yields the highest LE, suggesting that spatial coverage influences localisation. For \textit{arbitrary-input} LAM, LE is lowest for the tetrahedral shape on LOCATA and the vertical shape on STARSS23.

\vspace{-.4em}
\subsection{Model analysis and ablations}
\label{subsec:results:model_analysis}
\vspace{-.4em}

\noindent\textbf{Context is the main computational requirement.}
The Transformer accounts for $69\%$ of GFLOPs and $63\%$ of processing time (\Cref{fig:computational_load_comparison}), yet removing it causes the largest accuracy loss among individual ablations (\Cref{table:runtime_comparison}). The SLSTM and temporal attention contribute negligible FLOPs but substantial processing time despite operating on a single latent frame. Removing token comparison reduces FLOPs and memory without materially changing processing time. Removing both token comparison and the Transformer increases LE only to \ang{12.3} on LOCATA while improving LR to $0.63$, compared with an LE of \ang{31.8} on STARSS23, suggesting that contextual modelling is more important for localisation accuracy on STARSS23. Removing all three components reaches $0.124$ GFLOPs and \qty{0.272}{\milli\second} per input STFT frame, but LE deteriorates to \ang{26.1}/\ang{42.6} on LOCATA/STARSS23.

\begin{table}[H]
    \vspace{-1em}
    \centering
    \caption{Size, peak inference memory, and localisation of independently trained $4\to32$ component ablations.}
    \label{table:runtime_comparison}
    \vspace{.6em}
    \begingroup
\footnotesize
\setlength{\tabcolsep}{2.6pt}
\begin{tabularx}{\dimexpr\columnwidth+2pt\relax}{@{}Y r r r r r r@{}}
        \toprule
                & \multicolumn{2}{c}{Model} & \multicolumn{2}{c}{LOCATA} & \multicolumn{2}{c}{STARSS23}                                                   \\
        \cmidrule(lr){2-3}\cmidrule(lr){4-5}\cmidrule(l){6-7}
        Variant & Parameters                & Peak mem.                  & LE $\downarrow$              & LR $\uparrow$ & LE $\downarrow$ & LR $\uparrow$ \\
        \midrule
        baseline
                & 13.80 M                   & \qty{151.9}{\mega\byte}
                & 10.4                      & 0.53                       & 13.9                         & 0.14                                            \\
        $-$ SLSTM, temp. attn.
                & 10.65 M                   & \qty{143.2}{\mega\byte}
                & 11.5                      & 0.46                       & 24.8                         & 0.11                                            \\
        $-$ token comp.
                & 13.41 M                   & \qty{129.4}{\mega\byte}
                & 11.6                      & 0.46                       & 19.8                         & 0.14                                            \\
        $-$ Transformer
                & 8.53 M                    & \qty{154.6}{\mega\byte}
                & 40.2                      & 0.19                       & 36.9                         & 0.08                                            \\
        $-$ token comp., Transf.
                & 8.14 M                    & \qty{93.0}{\mega\byte}
                & 12.3                      & 0.63                       & 31.8                         & 0.18                                            \\
        \mbox{$-$ SLSTM, token comp.,} \hspace*{1em}Transformer
                & 6.04 M                    & \qty{85.0}{\mega\byte}
                & 26.1                      & 0.54                       & 42.6                         & 0.16                                            \\
        \bottomrule
\end{tabularx}
\endgroup

\end{table}

\noindent\textbf{RVQ largely preserves localisation accuracy.}
We compare continuous tokens with $N_q\in\{2,4,8,16\}$ at $K=1024$, $K \in \{2^k \mid k = 6,\ldots,11\}$ at $N_q=8$, shared and stage-specific codebooks, and equal 48-bit allocations $(N_q,K)\in\{(4,4096),(8,64),(12,16)\}$. Continuous tokens improve $4\to32$ LE only from \ang{10.4}/\ang{13.9} to \ang{10.1}/\ang{12.8} on LOCATA/STARSS23. The default RVQ therefore preserves localisation with a nominal payload of $N_q\log_2 K=80$ bits per token, a roughly $102$-fold reduction from the float32 representation, excluding the shared codebook. Independent sweeps favour $N_q\in\{4,8\}$ and $K=1024$; stage-specific codebooks offer no consistent gain (\ang{11.6}/\ang{13.7} versus \ang{10.4}/\ang{13.9}). At 48 bits, $(4,4096)$ reaches \ang{10.7}/\ang{18.2}, compared with \ang{58.6}/\ang{32.0} for $(8,64)$ and \ang{42.6}/\ang{37.0} for $(12,16)$.

\begin{figure}[!b]
    \vspace{-1.2em}
    \centering
    \footnotesize
    \begin{tikzpicture}

    \begin{axis}[
            name=main,
            width=0.95\columnwidth,
            height=0.45\columnwidth,
            xlabel={Band centre frequency [Hz]},
            ylabel={CMD},
            xmin=1,
            xmax=9,
            ymin=0,
            ymax=0.7,
            xtick={1,2,3,4,5,6,7,8,9},
            xticklabels={
                    1667,2000,2333,2667,3000,3333,3667,4000,4333
                },
            xticklabel style={
                    font=\scriptsize,
                    rotate=45,
                    anchor=east
                },
            ytick={0.1,0.2,0.3,0.4,0.5,0.6},
            yticklabel style={font=\footnotesize},
            grid=major,
            grid style={gray!18},
            label style={font=\footnotesize},
            every axis plot/.append style={
                    line width=0.8pt,
                    mark size=1.35pt
                },
            enlarge x limits=0.03,
            legend style={
                    at={(0.5,0.98)},
                    anchor=north,
                    legend columns=-1,
                    font=\scriptsize,
                    draw=none,
                    fill=white,
                    fill opacity=1.00,
                    text opacity=1,
                    row sep=0.05em
                },
            legend cell align={left},
            legend image code/.code={
                    \draw[mark repeat=2, mark phase=2, #1]
                    plot coordinates {(0cm,0cm) (0.30cm,0cm) (0.60cm,0cm)};
                },
        ]
        \addplot+[mark=o, solid, color=tokencomparisonlight] coordinates {
                (1,0.2750380557709024) (2,0.2854531821708254) (3,0.2976357615570153)
                (4,0.3170733163791075) (5,0.377248620898307)
                (6,0.39293353907680867) (7,0.43705708896360435)
                (8,0.47570473243755923) (9,0.49226892304686365)
            };
        \addlegendentry{Token comp.}

        \addplot+[mark=o, solid, color=decoderdark] coordinates {
                (1,0.24366401761881037) (2,0.23478128054771283) (3,0.23022698691343285)
                (4,0.2662476899455471) (5,0.3121238397399732)
                (6,0.3238407770054048) (7,0.36557286999925803)
                (8,0.3937979482363591) (9,0.4130192512030052)
            };
        \addlegendentry{Decoder}

        \addlegendimage{mark=none, dashdotted, color=black!70}
        \addlegendentry{Energy share}

        \addplot+[mark=none, dotted, color=decoderlight] coordinates {
                (1,0.2637259109312717) (2,0.2665537956922028) (3,0.27695076815700886)
                (4,0.31769563939048456) (5,0.37928774033337276)
                (6,0.40925343129714625) (7,0.440017748721027)
                (8,0.46014608149191705) (9,0.463645029245256)
            };
        \addplot+[mark=none, dotted, color=decoderdark] coordinates {
                (1,0.2745513054074851) (2,0.281127903319646) (3,0.2893825791582299)
                (4,0.32480119528823626) (5,0.37459517345109394)
                (6,0.39480026215868813) (7,0.4364375698078964)
                (8,0.4606676134921361) (9,0.46911880495823005)
            };

    \end{axis}

    \begin{axis}[
            at={(main.south west)},
            anchor=south west,
            width=0.95\columnwidth,
            height=0.45\columnwidth,
            xmin=1,
            xmax=9,
            ymin=0,
            ymax=0.7,
            axis x line=none,
            axis y line*=right,
            ylabel={Energy share},
            xtick=\empty,
            ytick={0.1,0.2,0.3,0.4,0.5,0.6},
            yticklabel style={font=\footnotesize},
            label style={font=\footnotesize},
            every axis plot/.append style={
                    line width=0.8pt,
                    mark size=1.35pt
                },
            enlarge x limits=0.03,
        ]

        \addplot+[mark=none, dashdotted, color=black!70] coordinates {
                (1,0.3659) (2,0.2138) (3,0.1408) (4,0.0977) (5,0.0418)
                (6,0.0525) (7,0.0520) (8,0.0163) (9,0.0110)
            };

    \end{axis}

    \begin{axis}[
            at={(main.north west)},
            anchor=north west,
            width=0.95\columnwidth,
            height=0.45\columnwidth,
            xmin=1,
            xmax=9,
            ymin=0,
            ymax=0.7,
            axis y line=none,
            axis x line*=top,
            xlabel={Frequency band},
            xtick={1,2,3,4,5,6,7,8,9},
            xticklabels={1,2,3,4,5,6,7,8,9},
            tick label style={font=\footnotesize},
            label style={font=\footnotesize},
            enlarge x limits=0.03,
        ]

    \end{axis}

\end{tikzpicture}
    \vspace{-2.3em}
    \caption{Band-wise correlation matrix distance (CMD; left axis) between target 32-channel CSMs and reconstructions after token comparison and the steering-matrix decoder; lower values indicate greater similarity. Solid and dotted lines show $32\to32$ and $4\to32$ VAR-LAM, respectively. The dash-dotted line (right axis) shows the mean pooled STFT energy share per band for $32\to32$ VAR-LAM.}
    \label{fig:band-cmd_over_frequency_bands-shares}
\end{figure}
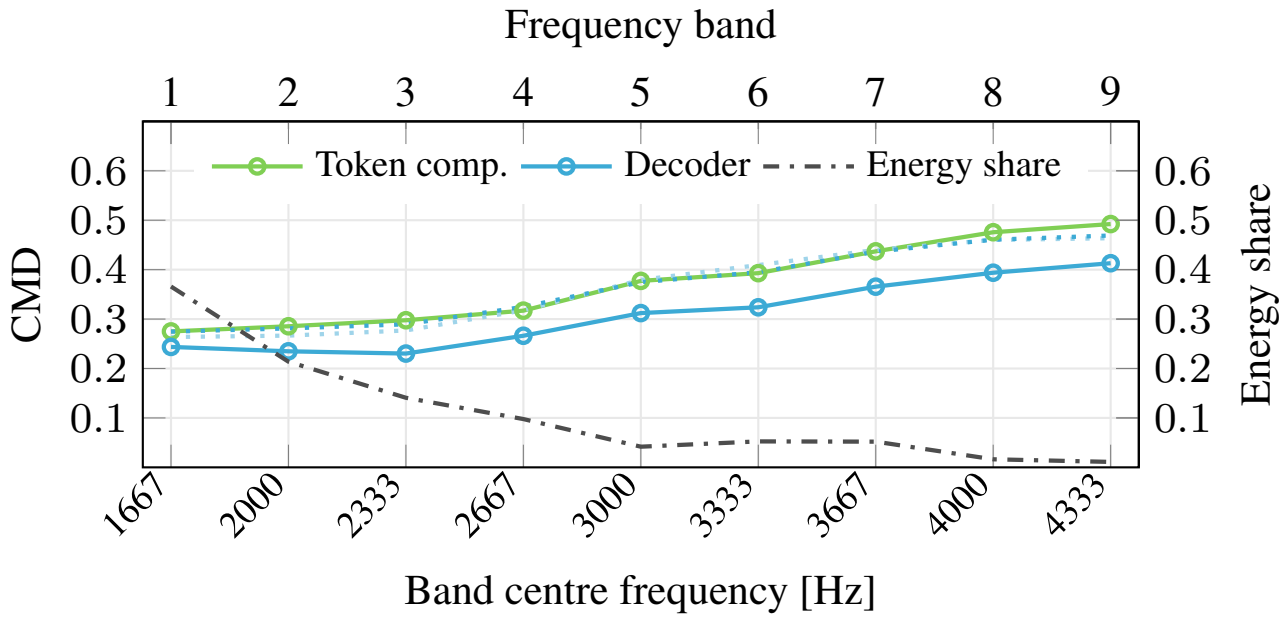

\noindent\textbf{CSM reconstruction quality.}
\Cref{fig:band-cmd_over_frequency_bands-shares} shows that the steering-matrix decoder affects $32\to32$ \textit{matched-channel} reconstruction and $4\to32$ \textit{upsampling} differently. For $32\to32$ VAR-LAM, it improves every frequency band and lowers energy-weighted CMD from $0.319$ to $0.256$, confirming that the decoder refines the reconstructed CSM. For $4\to32$, CMD remains nearly unchanged at $0.303$ before and $0.311$ after the steering-matrix decoder despite the localisation improvements.

The first three bands account for $72\%$ of the pooled STFT energy and exhibit the lowest CMD, indicating that reconstruction is most accurate in the bands carrying the largest energy share.


\vspace{-.4em}
\section{Conclusions}
\label{sec:conclusions}
\vspace{-.4em}

VAR-LAM extends LAM with geometry-conditioned target-array reconstruction from varying subsets of observed microphones. On LOCATA and STARSS23, its clearest benefit is for sparse arrays. \textit{Upsampling} from four observed microphones to the 32-channel Eigenmike reduces LE relative to four-microphone \textit{matched-channel} reconstruction. One \textit{arbitrary-input} model remains competitive across 4--32 observed microphones and generalises across array shapes, although \textit{fixed-input} models retain the best performance and flexibility requires spatially distributed observed microphones.

VAR-LAM generally reduces LE but has lower LR than LAM. Ablations show that contextual modelling is important for generalisation, RVQ preserves localisation in a compact latent representation, and lower-frequency bands exhibit higher pooled STFT energy shares and lower CMD. LAM has been demonstrated on Meta Aria glasses without microphone \textit{upsampling}~\cite{real-time}. The encoder produces one latent frame per two-second input; future work should determine whether greater temporal resolution improves LR without sacrificing robustness to microphone count and geometry.


\section{Acknowledgements}
\label{sec:acknowledgements}
This work was supported by the UK Engineering and Physical Sciences Research Council (EPSRC) through the AI Hub in Generative Models [grant number EP/Y028805/1]. 
P. J. Schmidt (QMUL) thanks Meta Platforms Inc. for financial support to travel and present this work at ICASSP 2027 in Toronto, Canada.

\bibliographystyle{IEEEbib}
\bibliography{refs}

@inproceedings{agg_rl,
  author    = {Baek, Min-Sang and Kim, Gyeong-Su and Kim, Donghyun and Chang, Joon-Hyuk},
  title     = {Physics-Informed Audio-Geometry-Grid Representation Learning for Universal Sound Source Localization},
  booktitle = {International Conference on Learning Representations},
  year      = {2026},
  url       = {https://proceedings.iclr.cc/paper_files/paper/2026/hash/ee860a9fa65a55a335754c557a5211de-Abstract-Conference.html}
}

@inproceedings{audiblelight,
  title     = {{AudibleLight} ({RC}): A Controllable, End-to-End {API} for Soundscape Synthesis Across Ray-Traced \& Real-World Measured Acoustics},
  author    = {Cheston, Huw and Stepien, Adrian and Azcarreta, Juan and Roman, Adrian S. and Chen, Chuyang and Bilen, Çağdaş and Roman, Iran R.},
  booktitle = {DMRN+ 20},
  year      = {2025}
}

@inproceedings{real-time,
  title     = {Real-Time Latent Acoustic Mapping on {Meta}'s {Aria} Glasses},
  author    = {Im, Sohyun and Azcarreta, Juan and Schmidt, Philipp J. and Stepien, Adrian and Bilen, Çağdaş and Jasonas, Arnoldas and Francl, Andrew and Roman, Iran R.},
  booktitle = {DMRN+ 21},
  year      = {2026}
}

@inproceedings{axial_attention,
  title     = {Axial attention in multidimensional transformers},
  author    = {Ho, Jonathan and Kalchbrenner, Nal and Weissenborn, Dirk and Salimans, Tim},
  booktitle = {Proceedings of the International Conference on Learning Representations},
  year      = {2020}
}

@article{carter1987coherence,
  author  = {Carter, G. Clifford},
  title   = {Coherence and Time Delay Estimation},
  journal = {Proceedings of the IEEE},
  volume  = {75},
  number  = {2},
  pages   = {236--255},
  year    = {1987},
  doi     = {10.1109/PROC.1987.13723}
}

@inproceedings{cmd,
  author    = {Herdin, Markus and Czink, Nicolai and Özcelik, Hüseyin and Bonek, Ernst},
  title     = {Correlation Matrix Distance, a Meaningful Measure for Evaluation of Non-Stationary {MIMO} Channels},
  booktitle = {2005 IEEE 61st Vehicular Technology Conference},
  volume    = {1},
  pages     = {136--140},
  year      = {2005},
  doi       = {10.1109/VETECS.2005.1543265}
}

@inproceedings{cnn_cov_upsampling,
  author        = {Adamopoulou, Marianthi and Sudarsanam, Parthasaarathy and Díaz-Guerra, David and Jiang, Meng and Politis, Archontis and Mousavirad, Seyed Jalaleddin and Virtanen, Tuomas and Lundgren, Jan},
  title         = {{CNN} Models for Microphone Array Covariance Matrix Upsampling and Acoustic Imaging},
  booktitle     = {IEEE International Symposium on Artificial Intelligence for Instrumentation and Measurement},
  year          = {2026},
  doi           = {10.1109/AI4IM69129.2026.11558232},
  eprint        = {2607.01295},
  archiveprefix = {arXiv}
}

@article{eigenscapeDataset,
  author  = {Green, Marc Ciufo and Murphy, Damian},
  title   = {{EigenScape}: A Database of Spatial Acoustic Scene Recordings},
  journal = {Applied Sciences},
  volume  = {7},
  number  = {11},
  pages   = {1204},
  month   = nov,
  year    = {2017}
}

@article{encodec,
  author  = {Défossez, Alexandre and Copet, Jade and Synnaeve, Gabriel and Adi, Yossi},
  title   = {High Fidelity Neural Audio Compression},
  journal = {Transactions on Machine Learning Research},
  year    = {2023},
  url     = {https://openreview.net/forum?id=ivCd8z8zR2}
}

@article{gi_doaenet,
  author  = {Baek, Min-Sang and Chang, Joon-Hyuk and Cohen, Israel},
  title   = {{DNN}-Based Geometry-Invariant {DOA} Estimation With Microphone Positional Encoding and Complexity Gradual Training},
  journal = {IEEE Transactions on Audio, Speech and Language Processing},
  volume  = {33},
  pages   = {2360--2376},
  year    = {2025},
  doi     = {10.1109/TASLPRO.2025.3577336}
}

@inproceedings{heikkinen2024,
  author    = {Heikkinen, Mikko and Politis, Archontis and Virtanen, Tuomas},
  title     = {Neural Ambisonics Encoding for Compact Irregular Microphone Arrays},
  booktitle = {IEEE International Conference on Acoustics, Speech and Signal Processing},
  pages     = {701--705},
  year      = {2024},
  doi       = {10.1109/ICASSP48485.2024.10447425}
}

@inproceedings{ijepa,
  author    = {Assran, Mahmoud and Duval, Quentin and Misra, Ishan and Bojanowski, Piotr and Vincent, Pascal and Rabbat, Michael and LeCun, Yann and Ballas, Nicolas},
  title     = {Self-Supervised Learning From Images With a Joint-Embedding Predictive Architecture},
  booktitle = {Proceedings of the IEEE/CVF Conference on Computer Vision and Pattern Recognition},
  pages     = {15619--15629},
  year      = {2023}
}

@inproceedings{improved_vqgan,
  title     = {Vector-Quantized Image Modeling with Improved {VQGAN}},
  author    = {Yu, Jiahui and Li, Xin and Koh, Jing Yu and Zhang, Han and Pang, Ruoming and Qin, James and Ku, Alexander and Xu, Yuanzhong and Baldridge, Jason and Wu, Yonghui},
  booktitle = {International Conference on Learning Representations},
  year      = {2022}
}

@misc{jepa,
  author = {LeCun, Yann},
  title  = {A Path Towards Autonomous Machine Intelligence},
  year   = {2022},
  url    = {https://openreview.net/forum?id=BZ5a1r-kVsf}
}

@inproceedings{lam,
  author    = {Roman, Adrian S. and Roman, Iran R. and Bello, Juan P.},
  title     = {Latent Acoustic Mapping for Direction of Arrival Estimation:
               {A} Self-Supervised Approach},
  booktitle = {Workshop on Applications of Signal Processing
               to Audio and Acoustics},
  year      = {2025},
  doi       = {10.1109/WASPAA66052.2025.11231008}
}

@inproceedings{locata,
  author    = {Löllmann, Heinrich W. and Evers, Christine and Schmidt, Alexander and Mellmann, Heinrich and Barfuß, Hendrik and Naylor, Patrick A. and Kellermann, Walter},
  title     = {The {LOCATA} Challenge Data Corpus for Acoustic Source Localization and Tracking},
  booktitle = {2018 IEEE 10th Sensor Array and Multichannel Signal Processing Workshop},
  pages     = {410--414},
  year      = {2018},
  doi       = {10.1109/SAM.2018.8448644}
}

@article{lubeck2023,
  author  = {Lübeck, Tim and Arend, Johannes M. and Pörschmann, Christoph},
  title   = {Spatial Upsampling of Sparse Spherical Microphone Array Signals},
  journal = {IEEE/ACM Transactions on Audio, Speech, and Language Processing},
  volume  = {31},
  pages   = {1163--1174},
  year    = {2023},
  doi     = {10.1109/TASLP.2023.3250841}
}

@inproceedings{miotello2024,
  author    = {Miotello, Federico and Terminiello, Ferdinando and Pezzoli, Mirco and Bernardini, Alberto and Antonacci, Fabio and Sarti, Augusto},
  title     = {A Physics-Informed Neural Network-Based Approach for the Spatial Upsampling of Spherical Microphone Arrays},
  booktitle = {IEEE International Workshop on Acoustic Signal Enhancement},
  pages     = {215--219},
  year      = {2024},
  doi       = {10.1109/IWAENC61483.2024.10694489}
}

@article{neural_srp,
  author  = {Grinstein, Eric and Hicks, Christopher M. and van Waterschoot, Toon and Brookes, Mike and Naylor, Patrick A.},
  title   = {The Neural-{SRP} Method for Universal Robust Multi-Source Tracking},
  journal = {IEEE Open Journal of Signal Processing},
  volume  = {5},
  pages   = {19--28},
  year    = {2024},
  doi     = {10.1109/OJSP.2023.3340057}
}

@inproceedings{phasecoder,
  title     = {{PhaseCoder}: Microphone Geometry-Agnostic Spatial Audio Understanding for Multimodal {LLM}s},
  author    = {Artem Dementyev and Wazeer Zulfikar and Sinan Hersek and Pascal Getreuer and Anurag Kumar and Vivek Kumar},
  booktitle = {43rd International Conference on Machine Learning},
  year      = {2026},
  url       = {https://openreview.net/forum?id=tU3raVqvYe}
}

@article{politis2020overview,
  author  = {Politis, Archontis and Mesaros, Annamaria and Adavanne, Sharath and Heittola, Toni and Virtanen, Tuomas},
  title   = {Overview and Evaluation of Sound Event Localization and Detection in {DCASE} 2019},
  journal = {IEEE/ACM Transactions on Audio, Speech, and Language Processing},
  volume  = {29},
  pages   = {684--698},
  year    = {2021},
  doi     = {10.1109/TASLP.2020.3047233}
}

@inproceedings{roman2024,
  author    = {Roman, Adrian S. and Roman, Iran R. and Bello, Juan P.},
  title     = {Robust {DoA} Estimation from Deep Acoustic Imaging},
  booktitle = {IEEE International Conference on Acoustics, Speech and Signal Processing},
  pages     = {1321--1325},
  year      = {2024},
  doi       = {10.1109/ICASSP48485.2024.10447883}
}

@inproceedings{rqvae,
  title     = {Autoregressive Image Generation Using Residual Quantization},
  author    = {Lee, Doyup and Kim, Chiheon and Kim, Saehoon and Cho, Minsu and Han, Wook-Shin},
  booktitle = {Proceedings of the IEEE/CVF Conference on Computer Vision and Pattern Recognition},
  pages     = {11523--11532},
  year      = {2022}
}

@inproceedings{schmidtIwaenc,
  author        = {Schmidt, Philipp and Cheston, Huw and Azcarreta, Juan and Stepien, Adrian and Bilen, Çağdaş and Roman, Iran R.},
  title         = {Mind the Microphone Gap: Benchmarking Array Upsampling Strategies for Latent Acoustic Mapping},
  year          = {2026},
  eprint        = {2607.24463},
  archiveprefix = {arXiv},
  primaryclass  = {cs.SD},
  url           = {https://arxiv.org/abs/2607.24463},
  booktitle     = {19th International Workshop on Acoustic Signal Enhancement}
}

@article{soundstream,
  author  = {Zeghidour, Neil and Luebs, Alejandro and Omran, Ahmed and Skoglund, Jan and Tagliasacchi, Marco},
  title   = {{SoundStream}: An End-to-End Neural Audio Codec},
  journal = {IEEE/ACM Transactions on Audio, Speech, and Language Processing},
  volume  = {30},
  pages   = {495--507},
  year    = {2021},
  doi     = {10.1109/TASLP.2021.3129994}
}

@article{srcnn,
  author  = {Dong, Chao and Loy, Chen Change and He, Kaiming and Tang, Xiaoou},
  title   = {Image Super-Resolution Using Deep Convolutional Networks},
  journal = {IEEE Transactions on Pattern Analysis and Machine Intelligence},
  volume  = {38},
  number  = {2},
  pages   = {295--307},
  year    = {2016},
  doi     = {10.1109/TPAMI.2015.2439281}
}

@misc{stairs,
  author    = {Roman, Iran R. and Politis, Archontis and Shimada, Kazuki and Cheston, Huw and Sudarsanam, Parthasaarathy and Díaz-Guerra Aparicio, David and Sun, Yifu and Shibuya, Takashi and Takahashi, Shusuke and Mitsufuji, Yuki},
  title     = {{STAIRS26}: {Sony-Tau} Acoustic Images of Real-World Scapes 2026},
  month     = apr,
  year      = 2026,
  publisher = {Zenodo},
  doi       = {10.5281/zenodo.18171005},
  url       = {https://doi.org/10.5281/zenodo.18171005},
  howpublished = {Zenodo},
  note         = {DOI: 10.5281/zenodo.18171005},
}

@inproceedings{starss,
  author    = {Shimada, Kazuki and Politis, Archontis and Sudarsanam, Parthasaarathy and
               Krause, Daniel Aleksander and Uchida, Kengo and Adavanne, Sharath and
               Hakala, Aapo and Koyama, Yuichiro and Takahashi, Naoya and
               Takahashi, Shusuke and Virtanen, Tuomas and Mitsufuji, Yuki},
  title     = {{STARSS23}: An Audio-Visual Dataset of Spatial Recordings
               of Real Scenes with Spatiotemporal Annotations of Sound Events},
  booktitle = {Advances in Neural Information Processing Systems},
  year      = {2023}
}

@inproceedings{transformer,
  title     = {Attention Is All You Need},
  author    = {Vaswani, Ashish and Shazeer, Noam and Parmar, Niki and Uszkoreit, Jakob and Jones, Llion and Gomez, Aidan N. and Kaiser, {\L}ukasz and Polosukhin, Illia},
  booktitle = {Advances in Neural Information Processing Systems},
  year      = {2017}
}

\end{document}